\documentclass[sigplan,nonacm]{acmart}
\setcitestyle{nocompress} %
\makeatletter
\AtBeginDocument{\let\NAT@space\@empty} %
\AtBeginDocument{%
  \fancyhead[LO,LE]{}%
  \fancyhead[RO,RE]{}%
}
\makeatother

\usepackage{amsmath,amsfonts}
\usepackage{bm}
\usepackage{array}
\usepackage[caption=false,font=normalsize,labelfont=sf,textfont=sf]{subfig}	
\usepackage{textcomp}
\usepackage{stfloats}
\usepackage{url}
\usepackage{verbatim}
\usepackage{graphicx}
\def\BibTeX{{\rm B\kern-.05em{\sc i\kern-.025em b}\kern-.08em
		T\kern-.1667em\lower.7ex\hbox{E}\kern-.125emX}}
\usepackage{balance}
\usepackage[switch]{lineno}

\usepackage[normalem]{ulem}
\usepackage{graphicx} %
\usepackage{pifont}
\usepackage{balance}
\usepackage{multirow}
\usepackage{enumitem}
\usepackage{lipsum}
\usepackage{xspace}
\usepackage[]{hyperref}
\usepackage{amsmath}
\usepackage{algorithm}
\usepackage{algpseudocode}
\usepackage{soul}
\usepackage{listings}
\usepackage{booktabs}

\usepackage{hyperref}
\usepackage{multirow}
\usepackage{marvosym}
\usepackage{multicol}
\usepackage{tikz}
\usepackage{orcidlink}
\usepackage{CJKutf8}
\usepackage{amsmath}
\usepackage{algorithm}
\usepackage{color}

\newcommand{\TODO}[1]{\textcolor{black}{#1}}

\newcommand{\NOTES}[1]{}

\newcommand{\CHN}[1]{}
\newcommand{\CLR}[1]{}

\newcommand{\observation}[2]{%
  \textbf{\ul{\mbox{\ding{72}}~Observation~#1: #2}}%
}

\AtBeginDocument{%
  \providecommand\BibTeX{{%
    Bib\TeX}}}

\begin{document}

\title{Beyond Token Balance: Chasing the Drifting Optimum of Expert Placement in MoE Serving}

\author{Yicheng Xing}
\affiliation{\institution{Tsinghua University}\city{Beijing}\country{China}}
\email{xingyc23@mails.tsinghua.edu.cn}
\author{Xiayi Wang}
\affiliation{\institution{Peking University}\city{Beijing}\country{China}}
\email{2201111560@stu.pku.edu.cn}
\author{Dahu Feng}
\affiliation{\institution{Tsinghua University}\city{Beijing}\country{China}}
\email{fengdh21@mails.tsinghua.edu.cn}
\author{Jianan Zhang}
\affiliation{\institution{Peking University}\city{Beijing}\country{China}}
\email{zhangjianan@pku.edu.cn}
\author{Yuping Zhao}
\affiliation{\institution{Peking University}\city{Beijing}\country{China}}
\email{yuping.zhao@pku.edu.cn}
\author{Rong Zhao}
\affiliation{\institution{Tsinghua University}\city{Beijing}\country{China}}
\email{r\_zhao@tsinghua.edu.cn}

\begin{abstract}

\TODO{Serving Mixture-of-Experts (MoE) models relies on expert parallelism,
which partitions experts across ranks and executes each MoE
layer as Dispatch, expert computation, and Combine. Production systems
tune the expert placement, the assignment of experts to ranks, by
balancing per-rank token counts on a recent window. 
We measure this practice on real hardware and find that token balance misranks placements.  Measurements on both $8\times$A100 and $8\times$RTX~3090 servers show that the fastest placements are typically far less token-balanced than the most balanced candidates. 
The reason is that a placement's latency depends on how the computation and communication it induces interact on the target platform, rather than on token counts alone.
Moreover, the serving workload drifts at token, request, and semantic timescales, so even a well-chosen placement grows stale and expert placement becomes an online tracking problem. }

Building on these findings, we present a system that evaluates, tracks, and realizes expert placements. 
\textbf{First,}  we build an evaluator that estimates the latency a candidate placement induces on a given MoE workload, and an optimizer guided by it quickly identifies low-latency placements. \textbf{Second,} we exploit drift signals at the three timescales to anticipate, track and absorb workload changes while proactively scheduling
incoming requests. \textbf{Third,} we implement our approach in vLLM.
On $8\times$A100 SXM, $8\times$RTX 3090, and a waferscale chip, it reduces end-to-end latency by 18.0\%, 43.4\%, and 22.2\% relative to token-balanced placements, respectively.
Our code is available at \url{https://github.com/myonie-git/moeving}.

\end{abstract}

\maketitle

\section{INTRODUCTION}
\label{s:intro}

\begin{CJK}{UTF8}{gbsn}

Mixture-of-Experts (MoE) models keep a large pool of experts in each layer and activate a few per token, decoupling parameter count from per-token computation~\cite{shazeer2017outrageously,lepikhin2020gshard,fedus2022switch,du2022glam,zoph2022stmoe,deepseekai2024deepseekv2}. MoE now underlies many frontier LLMs~\cite{guo2025deepseek,xu2026deepseek,yang2025qwen3,agarwal2025gpt,tencenthyteam2026hy3}, which production systems serve with expert parallelism (EP), partitioning the experts of each layer across GPUs or accelerator ranks~\cite{rajbhandari2022deepspeed,hwang2023tutel,li2023accelerating,zhu2025megascale,zhao2025insights}.
In each MoE layer,  a Dispatch All-to-All (A2A) routes token activations to the ranks hosting their selected experts, each rank runs its experts' feed-forward networks (FFNs) on the received tokens, and a Combine A2A returns the outputs to their source ranks for aggregation.
Routing selects each token's experts, while expert placement determines their host ranks. Different placements preserve routing decisions but reshape per-rank expert workloads and the traffic matrices of Dispatch and Combine.

\begin{figure}
	\centering
	\includegraphics[width=\linewidth]{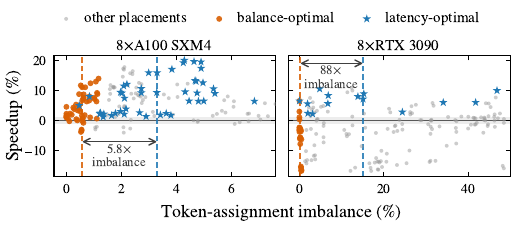}
	\caption{Token balance misranks expert placements.}
	\label{fig:1-balance}
\end{figure}

Because MoE routing is input-dependent, token assignments are often highly skewed across experts. 
Under a fixed placement, this skew creates uneven expert workloads and asymmetric Dispatch and Combine traffic across ranks. 
A step completes only when its slowest rank finishes, so an overloaded rank delays the whole layer.
Existing serving systems address this imbalance through expert migration and replication \cite{he2022fastermoe,liu2026director,deepseekai2025lplb}, capacity adjustment \cite{hwang2023tutel,huang2024toward}, and periodic placement recomputation \cite{nie2023flexmoe,zhai2023smartmoe,deepseekai2025eplb}.
Some approaches additionally account for topology, communication volume, computation estimates, or reconfiguration costs~\cite{go2025moetuner,tang2025moentwineunleashingpotentialwaferscale}.  
Nevertheless, these methods primarily  estimate expert load from token or assignment counts observed over a recent window and seek token-balanced placements. 
This practice implicitly assumes that token balance faithfully predicts execution balance. Under this assumption, the placement that minimizes the maximum token load should also minimize latency.

\begin{figure*}
	\centering
	\includegraphics[width=0.98\linewidth]{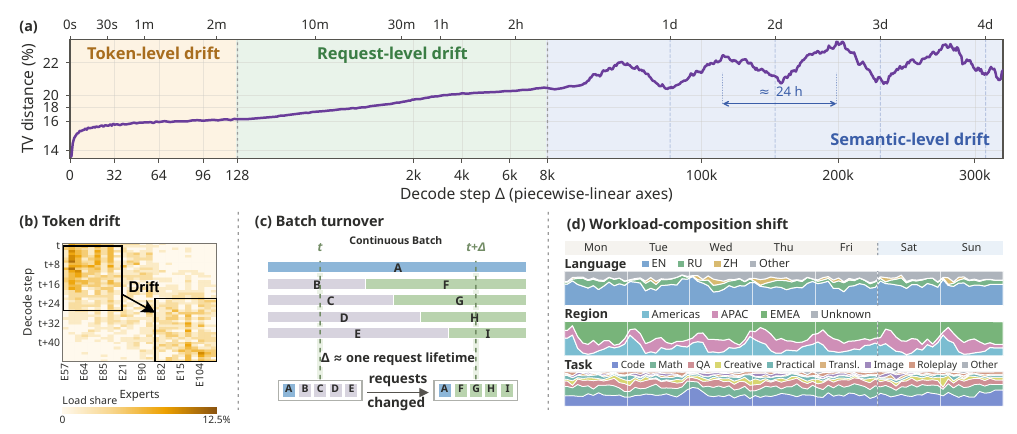}
	\caption{Multi-scale expert-load drift in MoE serving. (a) The measured curve exhibits token-level, request-level, and semantic-level drift; shading marks the primary regime at each scale. (b) Adjacent steps preserve similar load fingerprints, which gradually diverge as decoding proceeds. (c) Request completion continuously turns over the live batch. (d) Workload composition evolves over time.}
	\label{fig:1herofigure}
\end{figure*}

However, we measured this assumption on real hardware, and find that token balance alone can misrank expert placements. As shown in Figure \ref{fig:1-balance}, the token-assignment imbalance of the fastest measured placement is \TODO{$5.8\times$ and $88\times$} that of the most balanced candidates on $8\times$A100 SXM4 and $8\times$RTX 3090. We present two observations that explain this gap.
\observation{1}{token balance does not fully determine latency.}
The latency induced by a placement is determined by how expert computation and communication interact on the target platform, rather than by token balance alone.
\textbf{First}, on the computation side, \textbf{equal token counts do not imply equal computation time.} Experts execute as batched kernels whose execution time grows with batch size in coarse steps rather than proportionally, so ranks with identical
token totals can finish at different times.
\textbf{Second}, on the communication side, \textbf{equal per-rank token counts do not imply equal traffic, and equal traffic does 	not imply equal communication time.} Where each token's experts reside shapes the traffic matrix of Dispatch and Combine, and concurrent flows contend wherever their routes share a link.
\textbf{Third}, \textbf{computation and communication are further coupled in time, since each stage starts only when its inputs are ready. }Their overlap depends on when each rank becomes ready, which can hide or expose imbalance and cause the same placements to rank differently across platforms. Selecting a fast placement therefore requires estimating the execution time a candidate induces, rather than equalizing the tokens it assigns. We further discuss these mechanisms in Section~\ref{sec:g1nv}.

\begin{figure}
	\centering
	\includegraphics[width=0.9\linewidth]{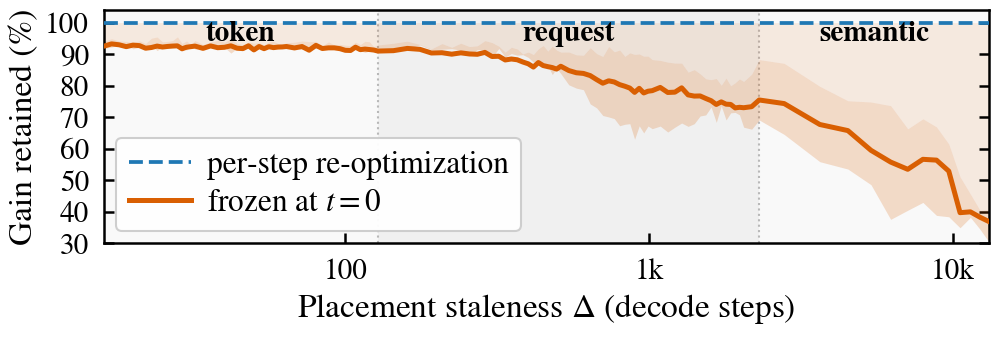}
	\caption{Achievable gain retained by a fixed placement as the workload evolves.}
	\label{fig:fig1b}
\end{figure}

However, correctly evaluating an expert placement only solves half of the problem. The serving workload drifts over time, and the placement optimum moves with it. 
As requests arrive, complete, and progress through decoding, both the composition of the live batch and the resulting expert-load distribution can change from one decoding iteration to the next. 
\observation{2}{the workload drifts at three different timescales.}
As Figure \ref{fig:1herofigure} shows, this evolution occurs at three concurrent timescales. At the \textbf{token level}, expert usage gradually drifts across adjacent decoding steps. At the \textbf{request level}, arrivals and completions turn over the live batch within hundreds or thousands of steps. At the \textbf{semantic level}, the workload mix shifts over days.  
These workload changes make a fixed placement stale. A placement optimized at $t=0$ captures less of the achievable gain as the workload evolves, with larger losses over request- and semantic-level timescales, as Figure~\ref{fig:fig1b} shows. Expert placement is therefore an online tracking problem rather than a one-time decision.

Building on these observations, we present a system that evaluates, tracks, and realizes expert placements in MoE serving. \textbf{First,} based on Observation 1, we build a placement evaluator that estimates the step latency induced by a candidate placement on the target platform. 
Given a routing trace, it reconstructs the per-rank expert batches and the pairwise Dispatch and Combine transfers, and follows how the two overlap and wait on each other until the step completes. 
We further develop an optimizer that, guided by the evaluator, quickly identifies a low-latency placement for the current workload. 
\textbf{Second, } based on Observation 2, we exploit workload signals at the token, request, and
semantic levels to track the moving placement optimum. Rather than simply re-optimizing the most recent window, the system absorbs, tracks and anticipates workload changes while proactively scheduling incoming requests. 
\textbf{Third, }we implement our approach in vLLM~\cite{kwon2023efficient} for GPU serving and evaluate it on GPU servers and a waferscale platform. 
On $8\times$A100 SXM, $8\times$RTX 3090, and a waferscale chip, the system reduces end-to-end latency by 18.0\%, 43.4\%, and 22.2\% relative to token-balanced placements, respectively.

\begin{figure}
	\centering
	\includegraphics[width=\linewidth]{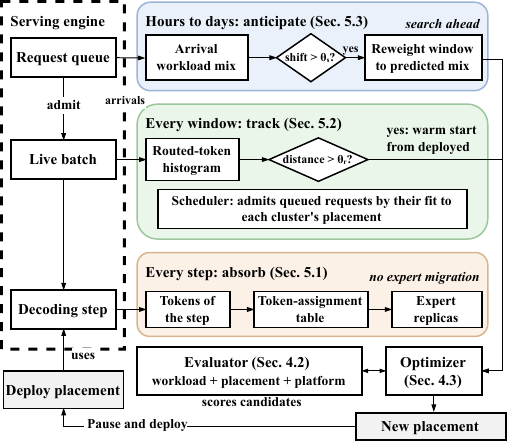}
	\caption{Overall workflow of the system.}
	\label{fig:overviewloops1colv4}
\end{figure}

\end{CJK}

\section{BACKGROUND AND MOTIVATION} 

\subsection{Mixture of Experts and Expert Parallelism}

An MoE layer 
uses a learned router to select the top-$k$ experts for each token~\cite{shazeer2017outrageously,lepikhin2020gshard,fedus2022switch,jiang2024mixtral,dai2024deepseekmoe}. 
Under \textbf{expert parallelism (EP)}, the model's experts are distributed across GPU or accelerator ranks~\cite{rajbhandari2022deepspeed,hwang2023tutel,li2023accelerating}. 
To execute the selected experts, a Dispatch All-to-All sends token activations to their hosting ranks for computation, and a Combine All-to-All returns the outputs to the source ranks for aggregation.

\textbf{Expert placement} determines which  rank hosts each expert. 
For fixed routing decisions, different placements preserve the model's logical computation but can yield different execution latencies by reshaping per-rank expert batches and the pairwise traffic matrices of Dispatch and Combine.

\subsection{MoE Serving Optimization}

During decoding, each active request generates one token per iteration. Continuous batching admits new requests and retires completed ones between iterations, improving utilization while changing the live batch's
composition~\cite{yu2022orca,kwon2023efficient,zheng2024sglang}.

MoE serving optimizations include expert-kernel acceleration~\cite{rajbhandari2022deepspeed,gale2023megablocks, 	tan2024scattered,deepseekai2025deepgemm,qian2024eps}, A2A overlap and traffic reduction~\cite{hwang2023tutel,li2023accelerating,zhang2025comet, deepep2025}, and scheduling for request admission and batch composition~\cite{yu2022orca,kwon2023efficient,sun2024llumnix, srivatsa2025preble,agrawal2024taming,patke2024queue,wu2026fastserve}.
A natural alternative is to optimize the expert placement itself, migrating experts between ranks, replicating hot experts, and periodically recomputing the assignment to reshape each rank's computation and communication 
\cite{he2022fastermoe,nie2023flexmoe,zhai2023smartmoe,deepseekai2025eplb,go2025moetuner}.
However, these placement methods typically reduce expert load to per-rank token counts and treat token-balanced placements as optimal. This formulation overlooks the fact that a placement's step latency arises from how the computation and communication it induces interact on the target platform, rather than from token counts alone,
as Figure~\ref{fig:1-balance} shows.

\subsection{MoE Workload Characterization}
\label{s:2-3-workload}

Recent work has profiled expert-selection behavior~\cite{muennighoff2024olmoe,xue2024openmoe,fang2025klotski} and shown that routing is not purely random~\cite{cai2024readme,bandarkar2026multilingual,he2024expertflow,du2024sida}. 
Activation traces exhibit temporal and spatial regularities that can guide resource scheduling, communication balancing, and expert placement~\cite{yu2026patternschaosforecastingdata,li2023accelerating,tairin2025emoe,xue2024moeinfinity}. 
Placement adaptation often relies on the same premise. Systems estimate expert loads from a recent observation window and periodically recompute expert replication or placement plans, implicitly assuming that the observed load remains representative of the workload served in the subsequent window~\cite{liu2024deepseek, deepseekai2025eplb,vllm2025epdeployment}. 

While prior work has established that expert routing contains exploitable regularities, the temporal validity of these observations for future placement decisions remains less understood. 
\textbf{To examine this gap, we collect multi-day, time-ordered serving traces~\cite{zhao2024wildchat}\footnote{The evaluator and the microbenchmarks of Section~\ref{s:evaluator}, the optimizer of Section~\ref{s:optimizer}, and the runtime of Section~\ref{s:design} are open source at \url{https://github.com/myonie-git/moeving}. We will also release the routing traces.} and track the aggregate expert-load distribution of the live batch at every decoding step.}
We measure how this distribution changes with the separation between steps.  
As Figure~\ref{fig:1herofigure} shows, the workload does not drift at a single rate but at three overlapping timescales, each with a different source. 
At the token level, adjacent decoding steps retain similar expert-load fingerprints, which gradually diverge as generation proceeds. 
At the request level, cumulative request admissions and completions reshape the aggregate workload over approximately one request lifetime. 
At the semantic level, changes in the mixture of languages, regions, and tasks shift the workload distribution over hours and days. This multi-timescale structure shows that recently observed workloads become stale at different rates, challenging placement mechanisms that rely on a single observation window or prediction horizon.

\section{System Overview}
\label{s:overview}
Our system combines platform-aware placement optimization with runtime adaptation to drifting MoE workloads, without changing the model, the routing, or the kernels. Figure~\ref{fig:overviewloops1colv4} shows the overall workflow.

\begin{figure}
	\centering
	\includegraphics[width=1\linewidth]{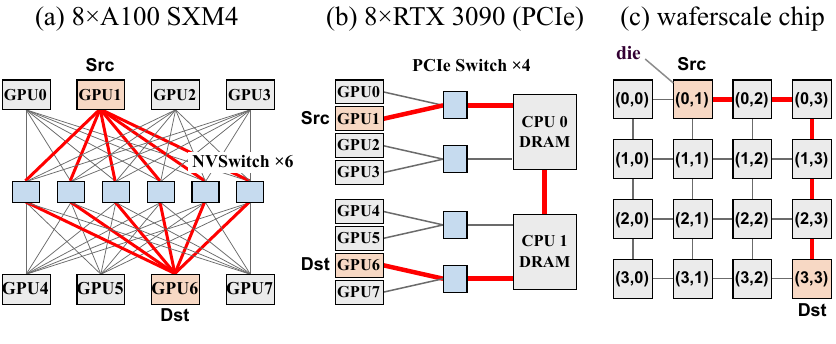}
	\caption{Topologies of the three platforms in this work.}
	\label{fig:3arch}
\end{figure}

\textit{\textbf{Section~\ref{s:4-1} provides a detailed mechanisms analysis and explains why token balance is suboptimal.}}
Given a routed workload, a candidate placement, and a platform profile, the evaluator of \textbf{Section~\ref{s:evaluator}} predicts step latency by modeling expert computation, communication, and their interaction. The optimizer of \textbf{Section~\ref{s:optimizer}} uses these predictions to search placements and replicas under per-rank memory constraints. Both run on the CPU beside the serving engine.  We demonstrate the system on the three platforms of Figure~\ref{fig:3arch}, whose interconnects differ~\cite{li2019evaluating}.

The runtime of \textbf{Section~\ref{s:design}} decides when to search, which workload to target, and when to install the result, absorbing, tracking, and anticipating drift at the token, request, and semantic levels. It also schedules queued requests across clusters by their fit to each placement.

\section{Analysis and Evaluator Design}
\label{sec:g1nv}
\subsection{Analysis of MoE Execution Mechanisms}
\label{s:4-1}

\begin{figure}
	\centering
	\includegraphics[width=1\linewidth]{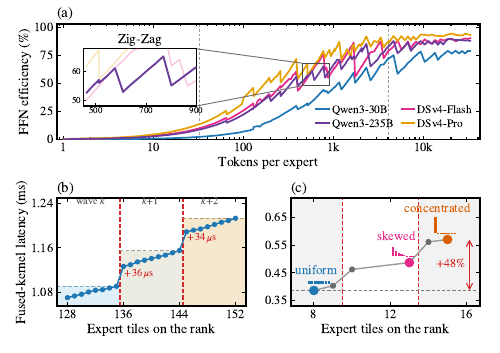}
	\caption{Token counts do not fully determine the FFN computation time. (a) Efficiency of the fused kernel against tokens per expert for four models. The inset shows the zig-zag at wave boundaries. (b) Kernel latency against expert tiles on a rank. (c) The same token total spread uniformly, skewed, or concentrated across a rank's experts yields different tile counts and latencies.}
	\label{fig:figfusedmech}
\end{figure}

\textbf{Fused expert computation.}
Per-rank token count does not fully determine expert-compute time. Production MoE systems execute the active experts on each rank through a fused kernel, sharing launch and scheduling overheads. Figure~\ref{fig:figfusedmech}(a) shows the kernel's FFN efficiency against the tokens per expert. At small batches, latency is dominated by fixed overheads and the cost of accessing the weights of the experts actually used. As the workload grows, each expert batch is independently rounded up to the kernel's tile granularity, and the resulting tiles are executed in a discrete number of GPU waves~\cite{nvidia2023matrix}. Latency therefore grows in steps, as Figure~\ref{fig:figfusedmech}(b) shows.
Tiles that fit in the current wave cost little, but the first spillover tile opens a low-occupancy tail wave that still costs a substantial fraction of a full wave, which also produces the zig-zag in Figure~\ref{fig:figfusedmech}(a). 
Because every expert pads separately, the distribution of the same tokens across experts changes the tile count. In Figure~\ref{fig:figfusedmech}(c), the  token total spread uniformly, skewed, or concentrated on a rank yields 8 to 16 tiles and a \TODO{48\%} spread in latency. Token-balanced ranks are therefore not necessarily compute-balanced.

\textbf{A2A communication.}
Per-rank token count does not fully determine communication traffic or communication time. 
Dispatch and Combine traffic depends on where each token's experts reside. 
 Local assignments require no network
transfer, while a token routed to multiple experts on one remote rank is transferred only once~\cite{luo2025occult}. 
Thus, placements with equal per-rank token counts can induce different traffic volumes and rank-pair distributions.

Communication time also depends on how the traffic is spread across the
network, not only on its amount~\cite{yao2024exploiting,li2026optimizing}.
Each transfer occupies the sender's outgoing link, the receiver's incoming link, and any links in between, and concurrent flows contend wherever their routes share a resource.
Concentrating popular experts on one rank can create Dispatch receive and Combine send bottlenecks even at unchanged total volume. 
The interconnect determines which links are shared and where contention arises. Traffic is also injected in bursts. Each exchange incurs a fixed startup cost that dominates at small batches. Token-balanced placements are therefore not necessarily communication-balanced.

\begin{figure}
	\centering
	\includegraphics[width=1\linewidth]{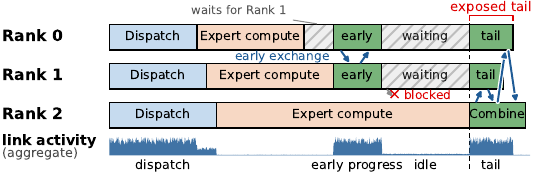}
	\caption{Execution timelines of expert computation and A2A communication.}
	\label{fig:figinteractgantt}
\end{figure}

\textbf{Compute and communication interaction.}
Expert computation and A2A communication also depend on each other. 
In each layer, every rank moves through Dispatch, expert computation, and Combine in order, and each stage can start only when its inputs are ready. 
Specifically, a rank can launch its expert kernel only after all required Dispatch rows have arrived, and it can enter Combine only after its local fused expert computation finishes. 
Because placements create different workloads across ranks, these events occur at different times. No global barrier forces all ranks to	 advance through the stages together.

As Figure~\ref{fig:figinteractgantt} shows, ranks that finish computation early can enter Combine and advance communication whose sources are already ready while another rank is still computing. Transfers that depend on the late rank remain blocked. The early ranks may therefore spend part of the time waiting rather than transferring data. Once the late rank becomes ready, only the remaining communication is exposed as a final communication tail. The amount of early progress depends on the communication backend.

A compute hotspot can therefore reappear as communication waiting on other ranks. Its final impact depends on whether it lies on the same execution path as a communication bottleneck. When the two hotspots align, their delays accumulate. When they occur on different ranks or at different times, one delay can partially hide the other. Two placements with similar standalone computation and communication costs can therefore exhibit different performance.

\begin{figure}
	\centering
	\includegraphics[width=1\linewidth]{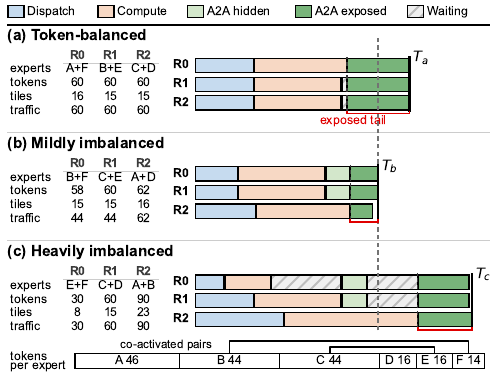}
	\caption{Execution timelines of the same workload under three placement configurations.}
	\label{fig:figmappingcasescompactfix}
\end{figure}

\textbf{Implications.} 
Figure~\ref{fig:figmappingcasescompactfix} illustrates these mechanisms across three placements of the same workload. The token-balanced placement in case~(a) still leaves compute time unequal and separates co-activated experts, which increases traffic. Its ranks also finish nearly together, which concentrates communication into a burst with little overlap. 
The heavily imbalanced placement in case~(c) leaves a long exposed tail behind its overloaded rank.
In contrast, case~(b) groups co-activated experts and staggers rank completion, allowing early communication to overlap late computation. This mildly imbalanced placement achieves the lowest latency in this example. These platform-dependent interactions motivate the joint evaluator of computation and communication in Section~\ref{s:evaluator}.

\subsection{Evaluator}

\label{s:evaluator}

\begin{table}
	\small
	\setlength{\tabcolsep}{3pt}
	\renewcommand{\arraystretch}{1.2}
	\centering
	\caption{Key notation for the evaluator.}
	\begin{tabular}{@{}lll@{}}
		\toprule
		Symbol & Description & Type \\
		\midrule
		$x$ & Routed MoE workload & input \\
		$m$ & Candidate expert placement & input \\
		$P,E,L$ & Numbers of ranks, experts, MoE layers & scalars \\
		$l$, $r$, $e$, $s$ & Layer, rank, expert, and sender indices & indices \\
		$\bm a_l$ & Per-rank ready times entering layer $l$ & $\mathbb R^{P}$ \\
		$N_l$ & Per-rank, per-expert assignment counts & $\mathbb Z^{P\times E}$ \\
		$Q^D_l,Q^C_l$ & Directed dispatch, combine bytes & $\mathbb R^{P\times P}$ \\
		$\bm G^{\mathcal P}$ & Fused expert-computation model & $N_l\!\rightarrow\!\mathbb R^{P}$ \\
		$\bm\Phi^{\mathcal P}_D,\bm\Phi^{\mathcal P}_C$ & A2A completion operators & $(\bm u,Q)\!\rightarrow\!\mathbb R^{P}$ \\
		$J(x,m)$ & Predicted MoE-path latency & scalar \\
		
		\bottomrule
		
		$\mathcal P$ &  Profile of the hardware and software stack & input \\
		
		\bottomrule
		
	\end{tabular}
	
	\label{tab:evaluator-notation}
\end{table}

\textbf{Overview. }Building on the analysis above, we develop a placement evaluator that jointly models expert computation, A2A communication, and their interaction. We also discuss how it adapts across platforms and software stacks.  Table~\ref{tab:evaluator-notation} summarizes the key notation used in this section.

Given a routed workload $x$, a candidate placement $m$, and a platform
profile $\mathcal{P}$, our evaluator predicts the latency of the step's
MoE path by advancing the per-rank ready times $\bm a_l$ through each MoE layer:

\begin{equation}
	\bm a_{l+1}
	= \bm\Phi^{\mathcal P}_{C}\!\left(
	\bm\Phi^{\mathcal P}_{D}\!\left(\bm a_l,\,Q^D_l\right)
	+ \bm G^{\mathcal P}\!\left(N_l\right),\;
	Q^C_l
	\right).
	\label{eq:1-main}
\end{equation}

Read from the inside out, Equation \eqref{eq:1-main} follows the execution order of one layer. For layer $l$, the Dispatch operator  $\bm\Phi^{\mathcal P}_D$ advances every rank from its current ready time through the directed Dispatch traffic $Q^D_l$. Adding the per-rank compute times
$\bm G^{\mathcal P}(N_l)$ gives the moment at which each rank completes its local expert computation and becomes ready for Combine. The combine operator $\bm\Phi^{\mathcal P}_C$ then advances the ranks through the return traffic $Q^C_l$, and its output is the ready-time vector of the next layer.  Both A2A operators take rank-specific release times rather than a common phase start. This allows early ranks to make progress before late ranks become ready and preserves the communication tail exposed by staggered arrivals.

Starting from \(\bm a_1=\bm 0\), we apply
Equation~\eqref{eq:1-main} over all \(L\) MoE layers.
The predicted latency of the complete MoE path is

\begin{equation}
	J^{\mathcal P}(x,m)=\max_r\, a_{L+1,r}.
	\label{eq:2-J}
\end{equation}

\textbf{Workload inputs.}
The inputs of Equation~\eqref{eq:1-main} come from a lowering step

\begin{equation}
	(x,\,m) \mapsto \bigl(N_l,\,Q^D_l,\,Q^C_l\bigr)
	\label{eq:3-Workload}
\end{equation}
which is constructed directly from the routed workload and the candidate placement. The workload $x$ assigns the expert selection of every token, while the placement $m$ determines which rank handles each of these assignments. 
$N_{l,r,e}$ counts the assignments that rank $r$ handles for expert $e$. With top-$k$ routing, a token contributes up to $k$ of them. $Q^D_{l,s,r}$ and $Q^C_{l,s,r}$ count the bytes that rank $s$ sends to rank $r$ during dispatch and combine, respectively. 
During dispatch, a token that activates several experts on the same rank is sent there only once. 
During combine, that rank merges the outputs of these experts and sends the result back only once.
The per-expert assignment counts $N_{l,r,e}$ form the workload matrix $N_l$, which is consumed by the expert-compute service $\bm G^{\mathcal P}$. Similarly, the byte counts $Q^D_{l,s,r}$ and $Q^C_{l,s,r}$ form the traffic matrices $Q^D_l$ and
$Q^C_l$, which are consumed by the corresponding dispatch and combine operators.

\textbf{Computation model.} 
The computation model \(\bm G^{\mathcal P}(N_l)\) predicts each rank's fused-expert execution time. Because a rank's active experts execute in one fused kernel, we model them jointly rather than sum per-expert estimates. We focus on one rank in one MoE layer. For rank $r$ at layer $l$, let \(n_e=N_{l,r,e}\) denote the assignments processed by expert \(e\), and let \(K\) be the number of active experts. We model the rank's execution time as

	\begin{equation}
		G=\max\bigl\{\,T_{\mathrm{CTA}}^{\mathcal P},\;F(K)\,\bigr\}+a
		\label{eq:4-core}
	\end{equation}
where $T_{\mathrm{CTA}}$ is the time  to  execute all thread blocks (CTAs) generated by the tiled FFN,  $F(K)$ is the time to load the $K$ active experts' weights from memory, and $a$ covers the kernel launch and the sorting, alignment, and activation work around the matrix multiplications. Weight loading and CTA execution are competing bottlenecks of the fused kernel, and the larger one determines the execution time.  We therefore take their maximum rather than their sum.

We derive $T_{\mathrm{CTA}}$ first.  The kernel computes each expert's gate and up projections as one matrix multiplication of output width $2i$, applies the activation, and projects back to width $h$ with the down projection.
To execute varying workloads efficiently,  the MoE runtime selects a kernel configuration according to the work induced by $x$ and $m$, and the hardware and software stack $\mathcal P$:

\begin{equation}
	\bigl(B_M,\,B_N,\,\mathrm{occ},\,\tau_{\mathrm{up}},\,\tau_{\mathrm{down}}\bigr)
	=\mathrm{config}^{\mathcal P}(x,\,m,\,r)
	\label{eq:5-config}
\end{equation}
which fixes the tile sizes $B_M$ and $B_N$.  The occupancy $\mathrm{occ}$ and the per-wave execution times $\tau_{\mathrm{up}}$ and $\tau_{\mathrm{down}}$ of the two projections follow from the chosen configuration and the platform. These parameters determine how the work is cut into thread blocks and how fast the blocks run.
	
Each expert pads its tokens to whole tiles of $B_M$
tokens, and every tile expands into thread blocks that cover the output widths of its two projections in slices of width $B_N$:
	
\begin{equation}
	\mathrm{CTA}_{\mathrm{op}}
	=\Bigl(\sum_{e=1}^{K}\Bigl\lceil\frac{n_e}{B_M}\Bigr\rceil\Bigr)
	\cdot\Bigl\lceil\frac{d_{\mathrm{op}}}{B_N}\Bigr\rceil,
	\qquad
	\mathrm{op}\in\{\mathrm{up},\mathrm{down}\}
	\label{eq:6-cta}
\end{equation}
where $\mathrm{op}$ ranges over the two projections, with output widths  $d_{\mathrm{up}}=2i$ and $d_{\mathrm{down}}=h$. 

$\mathrm{CTA}_{\mathrm{op}}$ counts the thread blocks the launch must execute for each projection.  The GPU executes the thread blocks in waves of $\mathrm{occ}\cdot N_{\mathrm{SM}}$ at a time~\cite{nvidia2023matrix,yu2021habitat}, where $\mathrm{occ}$ is the number of thread blocks each SM holds, as many as its registers and shared memory allow~\cite{nvidia2025cuda}, and $N_{\mathrm{SM}}$ is the number of SMs. Dividing the counts by the wave size gives $T_{\mathrm{CTA}}$:

\begin{equation}
	T_{\mathrm{CTA}}=\tau_{\mathrm{up}}
	\Bigl\lceil\frac{\mathrm{CTA}_{\mathrm{up}}}{\mathrm{occ}\cdot N_{\mathrm{SM}}}\Bigr\rceil
	+\tau_{\mathrm{down}}
	\Bigl\lceil\frac{\mathrm{CTA}_{\mathrm{down}}}{\mathrm{occ}\cdot N_{\mathrm{SM}}}\Bigr\rceil.
	\label{eq:7-wave}
\end{equation}
The above mechanisms explain the reason that the compute time grows in steps, as shown in Figure~\ref{fig:figfusedmech}b, and that two ranks with the same token total can have different execution times, as shown in Figure~\ref{fig:figfusedmech}c. 

The model separates placement-induced workload from platform-specific execution. Moving to a new GPU or software stack requires updating the profile $\mathcal P$, while the computation structure remains unchanged.

\textbf{Communication model.}
The communication operators $\bm\Phi_D$ and $\bm\Phi_C$ predict when each rank completes its A2A exchange. We describe a generic phase with the ready-time vector $\bm u$ and traffic matrix $Q$, and use the same operator for Dispatch and Combine.

Communication is challenging to model since concurrent transfers contend for shared resources~\cite{massoulie2000bandwidth}. 
We therefore treat the A2A exchange as a set of rank-pair flows, which captures resource contention while remaining cheap to evaluate.  A flow is one directed transfer between a pair of ranks.
Each nonzero off-diagonal entry $Q_{s,r}$ of $Q$ defines a flow from rank $s$ to rank $r$, with the ready times $u_s$ and $u_r$ of its sender and receiver, its payload $Q_{s,r}$, and its route:
\begin{equation}
\mathrm{flow}_{s,r}
=
\left(
u_s,\,
u_r,\,
Q_{s,r},\,
\mathrm{route}^{\mathcal P}(s,r)
\right),
\end{equation}
where $\mathrm{route}^{\mathcal P}(s,r)$ is the ordered list of resources the flow traverses from rank $s$ to rank $r$. Two flows contend only where their routes share a resource.

\TODO{Rank $r$ completes} the phase once all of its incoming and outgoing flows are delivered:
\begin{equation}
\bigl[\bm\Phi(\bm u,\,Q)\bigr]_r
=
\max\left\{
\max_s T_{s,r},
\max_s T_{r,s}
\right\},
\end{equation}
where $T_{s,r}$ is the completion time of the incoming flow $s\!\to\!r$, and $T_{r,s}$ is the completion time of the outgoing flow $r\!\to\!s$. 

Next, we compute the completion time $T_{s,r}$ for $\mathrm{flow}_{s,r}$. It is the sum of the time $\max\{u_s,u_r\}$ when both endpoints are ready, the fixed startup latency $\lambda_{s,r}$ given by the platform profile, and the transmission time $Q_{s,r}/\bar{B}_{s,r}$~\cite{thakur2005optimization,alexandrov1995loggp}:
\begin{equation}
T_{s,r}
=
\max\{u_s,u_r\}
+
\lambda_{s,r}
+
\frac{Q_{s,r}}{\bar{B}_{s,r}}
\end{equation}
where $\bar{B}_{s,r}$ is the average effective bandwidth received by the flow during transmission. The values $u_s$, $u_r$, $\lambda_{s,r}$, and $Q_{s,r}$ are obtained directly from the execution state, platform profile, and traffic matrix, so we only need to compute $\bar{B}_{s,r}$.

For $\mathrm{flow}_{s,r}$, let $\Pi_{s,r}$ be the set of shared communication resources it uses. \TODO{For any resource $k\in\Pi_{s,r}$,} $B_k$ is the maximum bandwidth of the resource, and $w_{k,(s,r)}(t)$ is the share of that bandwidth assigned to the flow at time $t$.
Thus, the flow receives $w_{k,(s,r)}(t)B_k$ on resource $k$, and its transmission rate is limited by the bottleneck resource on its route. This rate changes over time as other flows start or finish~\cite{velho2013validity}, so we average the instantaneous bottleneck bandwidth over the transmission interval $I_{s,r}$ to obtain the flow's effective bandwidth:
\begin{equation}
\bar{B}_{s,r}
=
\mathbb{E}_{t\in I_{s,r}}
\left[
\min_{k\in\Pi_{s,r}}
w_{k,(s,r)}(t)B_k
\right].
\end{equation}
The accuracy of $\bar{B}_{s,r}$ therefore directly affects the prediction accuracy of $\bm\Phi$. 
We develop a fast and accurate solver for $\bar B_{s,r}$ in Appendix~\ref{app:comm-solver}.

This model explains why placements with the same total traffic can still have different communication latencies. Routes determine which resources the flows share in space, and ready times determine how the flows overlap in time.

\textbf{Generality.}
Performance depends on the specific hardware and software stack. Our evaluator therefore separates the workload from platform-specific execution. 
The matrices \(N_l\), \(Q^D_l\), and \(Q^C_l\) describe the workload, which is independent of the hardware platform and the software stack.  
The profile \(\mathcal P\) specifies how the platform serves this workload. Hardware and software characteristics that are directly available, including the SM count \(N_{\mathrm{SM}}\), \TODO{interconnect topology}, routing rule, and link bandwidths, are represented explicitly. Implicit behaviors, such as the kernel-configuration choice and the weight-load time, are calibrated through targeted microbenchmarks rather than inferred from end-to-end placement latencies. \textbf{Each profile is calibrated once per platform by our microbenchmarks and reused across models and workloads.}
Together, these choices give the evaluator cross-platform generality,
which we validate on multiple platforms in Section~\ref{s:eval}.  
Also, our evaluator can model rank-level stragglers through rank-specific service profiles.

\subsection{Optimizer}
\label{s:optimizer}

We build an optimizer around the evaluator. Given a routed workload $x$, it searches for a placement $m$ that minimizes the
predicted latency $J^{\mathcal P}(x,m)$ under the ranks' memory capacity. 
It optimizes layers independently using a linear-programming (LP) lower bound, exact incremental pricing, and bottleneck-guided search.

For each layer, an LP relaxation replaces discrete expert-to-rank decisions with fractional assignments~\cite{lenstra1990approximation} and uses linear lower bounds for computation and communication, while retaining placement and capacity constraints. Its optimum lower-bounds the evaluator's cost for any feasible placement. Layers farther from this bound receive more search effort, while search stops on those already close to it. Rounding the LP solution also provides a starting placement.

The search then begins from several starting placements, including the one in use and the LP rounding, and keeps the best one.
It improves the placement iteratively, keeping a change only if it lowers the predicted latency. To price these changes cheaply, the optimizer caches the assignment counts, the traffic matrices, and a per-token record of the ranks serving each token. Because each change moves only a few experts, we reprice it exactly by patching the cached state of the affected tokens.
This incremental pricing 
is about 50$\times$ faster than whole-step re-evaluation, as Figure~\ref{fig:figoptmulticorex4096} shows.

The evaluator identifies the rank and computation or communication term determining each layer's latency, directing search to
the bottleneck. Changes that leave this bottleneck unchanged cannot lower latency. For computation bottlenecks, the optimizer favors changes crossing tile, CTA-round, or kernel-configuration boundaries, avoiding changes that leave predicted compute time unchanged. For communication bottlenecks, it favors changes that reduce traffic on critical routes or remove dependencies on late ranks. If none improves latency, it widens the candidate set before stopping.

\section{RUNTIME DESIGN}

\label{s:design}

Section~\ref{sec:g1nv} identifies a low-latency placement for a known workload. In live serving, however, the system must determine a placement before fully observing the workload that will execute under it. This workload continues to drift at token, request, and semantic timescales, as Section~\ref{s:2-3-workload} shows. 
Accordingly, we develop three runtime mechanisms to absorb token-level drift, track request-level drift, and anticipate semantic-level drift, as described below.

\subsection{Absorbing Token-Level Drift}

\label{s:token-level}
\begin{figure}
	\centering
	\includegraphics[width=1\linewidth]{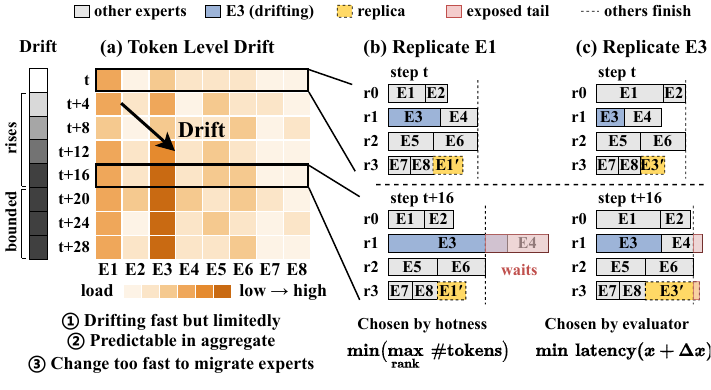}
	\caption{Absorbing token-level drift with evaluator-selected replicas.}
	\label{fig:tokenmechv13}
\end{figure}

\begin{figure}
	\centering
	\includegraphics[width=1\linewidth]{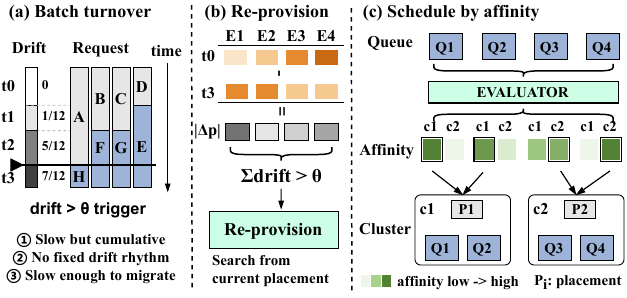}
	\caption{Tracking request-level drift through re-provisioning and scheduling.}
	\label{fig:requestmechv16}
\end{figure}

Token-level drift arises from changes in expert selections within active requests, even without request arrivals or completions.
Three properties shape our design.
First, the drift from the initial step rises rapidly but soon stabilizes within a limited range, as Figure~\ref{fig:tokenmechv13}(a) shows.
Second, expert selections are volatile per token, but aggregate loads remain predictable across steps.
Third, a placement fitted more tightly to one step loses more of its latency gain as the workload drifts. %

Recomputing and installing placements at every step is difficult to amortize, so we do not track each change with a new placement.
Instead, we try to provision a static configuration that absorbs the range of workloads expected over a short token window. 
Surprisingly, we find that a few well-chosen replicas, together with an assignment of tokens among expert replicas, absorb most of the token-level drift. 
Without replication, an expert's load is pinned to its owner rank and can move only with the expert's weights, 
whereas a few replicas can relieve a hotspot by redirecting assignments rather than moving weights.
Two design choices make this effective.  One is that we choose replicas by how well they absorb the drift in the evaluator's assessment  rather than by their hotness at a single step, which Figure~\ref{fig:tokenmechv13}(b) and (c) contrast.
The other is that the assignment divides an expert's load across its replicas at run time, so a drift in that load is spread over several ranks.

Before deployment, the optimizer of Section \ref{s:optimizer} searches placements using a recent window, and the system keeps the one with the lowest mean predicted latency over the full window. It then adds replicas one at a time, retaining each only if it further lowers that mean, and precomputes a token-assignment table for these replicas.  
This static provisioning absorbs most of the impact of token-level drift, as Section~\ref{s:eval} shows. The deployed configuration stays fixed until the request level of Section~\ref{s:request-level} triggers a new deployment.

\begin{figure}
	\centering
	\includegraphics[width=1\linewidth]{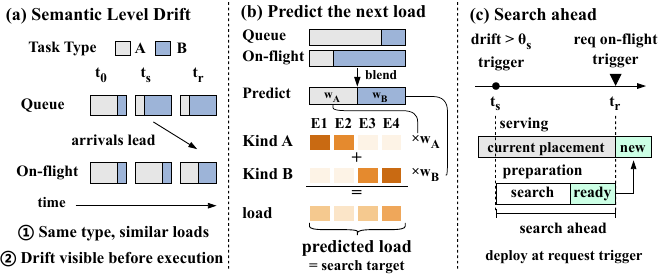}
	\caption{Anticipating semantic-level drift through early placement search.}
	\label{fig:semanticlevelv2}
\end{figure}

\subsection{Tracking Request-Level Drift}
\label{s:request-level}

Request-level drift comes from  request turnover in the live batch. 
As completed requests leave and new ones enter, the aggregate expert workload gradually departs from the workload used to provision the current placement. 
We observe two properties of request-level drift that shape request-level control. 
First, the drift is gradual but cumulative, as Figure~\ref{fig:requestmechv16}(a) shows.
Each arrival or completion  changes only a small fraction of a large batch, but accumulated changes can exceed what the token-level provisioning absorbs.
Second, the drift is slow enough to amortize re-provisioning but follows no fixed schedule.
Depending on how incoming requests differ from those they replace, the aggregate expert workload may shift rapidly or slowly.

We therefore trigger re-provisioning on measured workload drift rather than at fixed intervals. 
The runtime counts tokens routed to each expert over a recent window, measures its distance from the distribution recorded at provisioning time, and judges whether the deployed placement still fits.
When the distance exceeds a threshold, it re-provisions the whole cluster, as Figure~\ref{fig:requestmechv16}(b) shows. The optimizer searches from the deployed placement rather than from scratch to reduce expert-weight movement and search time.

Turnover also creates opportunities to decide where new requests run. The evaluator supports both placement search and request scheduling. The optimizer of Section~\ref{s:optimizer} fixes the
workload and searches for a placement, whereas the scheduler fixes the placements and searches over request-to-cluster assignments. When clusters expose different placements, it estimates each queued request's cost under each
placement, as Figure~\ref{fig:requestmechv16}(c) shows. It jointly assigns a quota-balanced group of requests, weighing each request's fit to a placement against each cluster's assigned load.

\subsection{Anticipating Semantic-Level Drift}
\label{s:semantic-level}

Semantic-level drift comes from changes in the composition of the request population. 
We observe two properties that make part of this drift visible in advance, as Figure~\ref{fig:semanticlevelv2}(a) shows.
First, each language or task keeps a stable expert-load fingerprint, while the proportions of these categories vary.
Second, request language and task can be identified on arrival, allowing the incoming expert workload to be estimated before execution. These estimates can reveal shifts before they appear in the routed-token distribution monitored at the request level.

The runtime compares the arriving mix with the mix used to provision the current deployment. When their distance exceeds a threshold, it blends the served and arriving mixes to predict the mix at the next re-provisioning, as Figure~\ref{fig:semanticlevelv2}(b) shows. It reweights the recent window to match this prediction and searches a candidate deployment using the procedure of Section~\ref{s:token-level}. Because the arrivals lead the drift, the search can begin before the request-level trigger fires, and the prepared deployment is installed when it does, as Figure~\ref{fig:semanticlevelv2}(c) shows.

\begin{figure}
	\centering
	\includegraphics[width=1\linewidth]{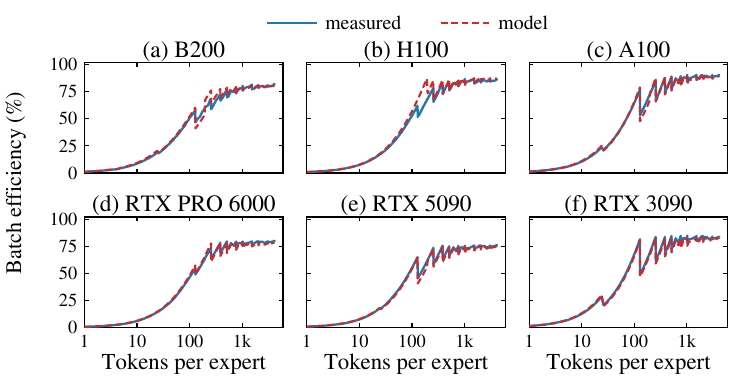}
	\caption{Prediction accuracy of the computation model across GPUs.}
	\label{fig:figbatcheffqwen235bdensek32}
\end{figure}

\begin{figure}
	\centering
	\includegraphics[width=1\linewidth]{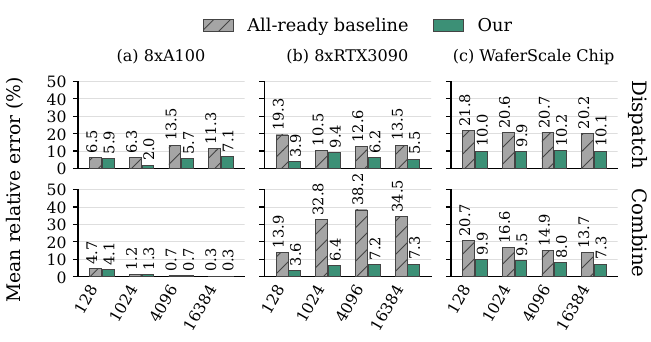}
	\caption{Prediction accuracy of the communication model.}
	\label{fig:figcommunicationaccuracydispatch}
\end{figure}

\section{EVALUATION}
\label{s:eval}

We evaluate on three platforms: an 8$\times$A100 SXM~\cite{nvidia2020a100} server with NVLink, an 8$\times$RTX 3090~\cite{nvidia2021ampere} server over PCIe, and a waferscale chip, as Figure~\ref{fig:3arch} shows. Results are measured on vLLM 0.18.0 with PyTorch 2.10, CUDA 12.8, and NCCL 2.27.5.
The models are Qwen3-30B, Qwen3-235B~\cite{yang2025qwen3}, Hunyuan-3~\cite{tencenthyteam2026hy3}, DeepSeek-V4-Flash~\cite{xu2026deepseek}, and DeepSeek-V3/R1~\cite{guo2025deepseek}. Workloads are routing traces collected from serving WildChat~\cite{zhao2024wildchat} prompts. Each platform profile is calibrated once with single-GPU microbenchmarks. The token-balance baseline uses the EPLB implementation in vLLM~\cite{deepseekai2025eplb}.

\subsection{Evaluator and Optimizer}

\begin{figure}
	\centering
	\includegraphics[width=1\linewidth]{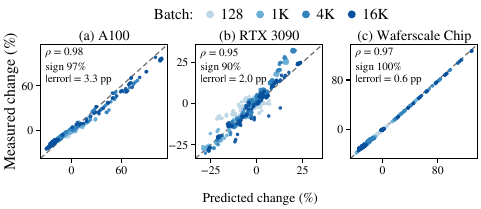}
	\caption{Prediction accuracy of the placement evaluator.}
	\label{fig:figevaluatoraccrtxnohot}
\end{figure}

\begin{figure}
	\centering
	\includegraphics[width=1\linewidth]{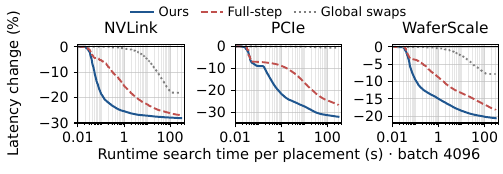}
	\caption{Search efficiency of the optimizer.}
	\label{fig:figoptmulticorex4096}
\end{figure}

\textbf{Computation Model Accuracy.}
We validate the computation model $\bm G^{\mathcal P}$ on six GPUs from three architecture generations~\cite{nvidia2025hopper,nvidia2025blackwell}, both data-center and consumer parts.
Each GPU is profiled once with single-GPU microbenchmarks of the fused MoE kernel, and the resulting measurements are used for calibration but not validation.
In this experiment, each GPU runs 32 active experts of the Qwen3-235B FFN shape under equal loads ranging from 1 to 4096 tokens per expert. Batch efficiency is the FFN throughput normalized to the highest measured throughput for this shape on each GPU. Figure~\ref{fig:figbatcheffqwen235bdensek32} shows that the predicted batch efficiency closely matches the measurements across expert batch sizes. The median absolute relative error in execution time is 2.7\%, and 97\% of predictions are within 10\% of measurements.

\textbf{Communication Model Accuracy.}
We evaluate the Dispatch and Combine operators $\bm\Phi$ given each phase's traffic matrix and per-rank ready times. GPU ready times and phase durations are obtained from shared Nsight timelines~\cite{nvidia_nsight_systems} on A100 and RTX  3090. The waferscale reference uses an independent cycle-accurate mesh simulator. Each phase is timed from the earliest rank start to the latest rank completion. To assess whether accounting for different rank ready times improves prediction accuracy, we compare our model with an all-ready baseline. The baseline uses the same traffic matrix and resource model but assumes that communication starts only after all ranks are ready. Figure~\ref{fig:figcommunicationaccuracydispatch} compares the mean absolute relative errors in phase latency across batch sizes. Averaged over Dispatch and Combine, our model yields errors of \TODO{3.39\%, 6.19\%, and 9.37\%} on A100, RTX 3090, and waferscale, respectively. The corresponding errors of the all-ready baseline are \TODO{5.57\%, 21.92\%, and 18.66\%}.

\textbf{Evaluator Accuracy.} 
We compare predicted and observed latency changes relative to the default placement, with predictions frozen before evaluation. GPU results use hardware measurements, while waferscale results use event-driven simulation.  Figure~\ref{fig:figevaluatoraccrtxnohot} shows that predictions generally follow the observed changes. The median Spearman rank correlations~\cite{spearman1904proof}, computed across placements for each workload, are \TODO{0.98, 0.95, and 0.97} on A100, RTX 3090, and waferscale, respectively. The corresponding median absolute errors in the predicted latency changes are \TODO{3.3, 2.0, and 0.6} percentage points, respectively.

\textbf{Optimizer Performance.}
We first evaluate how placement quality improves with search time for Qwen3-235B at a batch size of 4096. We run the optimizer on an AMD EPYC 9554 server.
To assess search efficiency, we compare our optimizer with two baselines. The first uses the same search procedure and CPU resources but recomputes the entire step for each candidate instead of using incremental pricing. The second is a single-core global-swap baseline that evaluates candidate swaps across all layers and accepts only the best improving swap found in each round. Our optimizer instead searches each layer independently, allowing improvements in different layers to be accepted in parallel. 
Figure~\ref{fig:figoptmulticorex4096} shows that our optimizer produces improved placements after about 1\,s of search. Full-step recomputation requires \TODO{32--49\,s} to reach the same predicted latency, while the global-swap baseline does not reach it within 300\,s. The optimizer can therefore provide a useful placement after a short search and refine it further when more time is available.

\begin{figure*}
	\centering
	\includegraphics[width=0.99\linewidth]{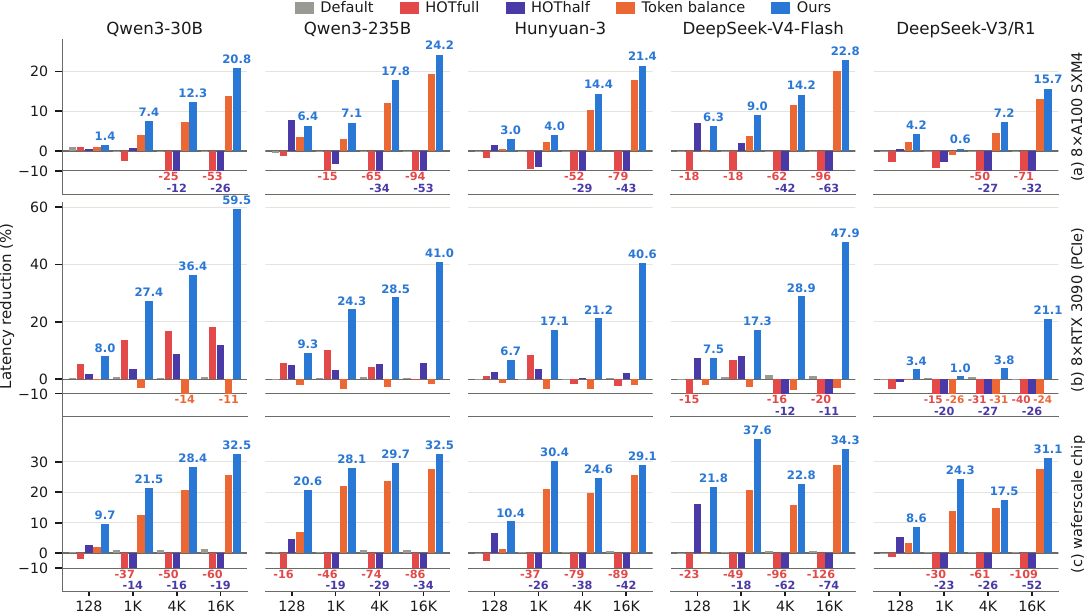}
	\caption{Latency reduction of expert placements over the default placement across models and platforms.}
	\label{fig:figexamcombined}
\end{figure*}

\textbf{Overall Performance}. We next evaluate placement performance across models and batch sizes. We compare our configurations with the following baselines:

\begin{itemize}[leftmargin=1.5em]
	\item \textbf{Default.} Experts are assigned to ranks in contiguous blocks, with an equal number of experts per rank.
	\item \textbf{HOTfull and HOThalf.} The hottest experts fill all or half of one rank's expert slots.
	\item \textbf{Token balance (EPLB).} Experts are assigned in decreasing order of token load to the least-loaded rank.
\end{itemize}

For each workload, we limit the optimizer's placement search to 5\,s.
Figure~\ref{fig:figexamcombined} compares placement performance relative to the default placement. 
Our configurations reduce latency by up to \TODO{24.2\%, 59.5\%, and 37.6\%} on A100, RTX 3090, and waferscale, respectively. 
Our lead over token balancing is \TODO{33.0\%, 138.8\%, and 32.4\%} of our gain over the default placement on average, respectively.
The PCIe fraction exceeds 100\% because token balancing increases
latency relative to the default placement.
Token balancing improves performance on A100 and waferscale but often slows execution on PCIe, whereas our configurations generally outperform token balancing. Notably, token balancing can spread the experts selected by the same token across more ranks, increasing Dispatch and Combine traffic. On communication-bound platforms such as the 8$\times$RTX3090 PCIe system, this additional communication cost outweighs the benefit of more balanced expert loads.

\subsection{Runtime Evaluation}

\begin{figure}
	\centering
	\includegraphics[width=0.96\linewidth]{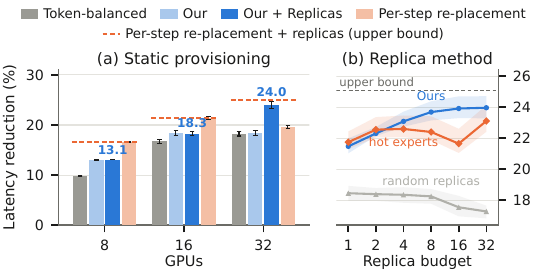}
	\caption{Latency reductions from expert placement and replication under token-level drift.}
	\label{fig:figtokenladder}
\end{figure}

\textbf{Token Level.}
We isolate token-level drift by keeping the request set fixed, using Qwen3-235B traces at a batch size of 4096. Configurations are provisioned using earlier steps of each window and evaluated on later steps. The placement remains fixed during evaluation. Figure~\ref{fig:figtokenladder}(a) compares predicted latency reductions relative to the default placement under an A100-calibrated evaluator. Our static configuration reduces predicted latency by \TODO{13.09\%, 18.25\%, and 23.96\%} relative to the default placement with 8, 16, and 32 GPUs, respectively. Figure~\ref{fig:figtokenladder}(b) compares replica selection methods on 32 GPUs. Our method maintains its gains as the replica budget grows, whereas hotness-based and random replication can reduce performance.

\begin{figure}
	\centering
	\includegraphics[width=0.98\linewidth]{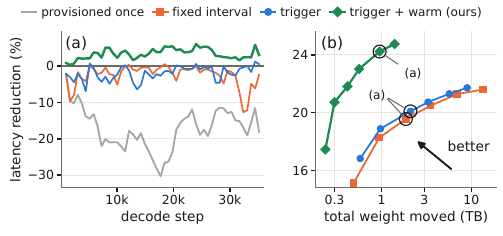}
	\caption{Latency reduction and migration cost under request-level drift. (a) Latency reduction relative to cold-start re-provisioning every 256 decoding steps. (b) Mean latency reduction relative to the default placement versus total weight moved for different re-provisioning strategies.}
	\label{fig:figrequestdriftsteps}
\end{figure}

\textbf{Request Level.}
We replay a week of Qwen3-235B routing traces with continuous batching at batch size 4096, predicting step latencies for A100. 
We compare a fixed initial configuration with fixed-interval and drift-triggered re-provisioning, each with and without warm starts. Our method combines drift-threshold triggering with searches initialized from the deployed placement.
Figure~\ref{fig:figrequestdriftsteps}(a) reports latency reduction relative to 
re-provisioning every 256 decoding steps. 
Even with cold starts, drift triggering reduces the p95 per-step slowdown relative to the reference from \TODO{10.87\%} under fixed-interval re-provisioning to \TODO{6.06\%}. Our triggered warm-started policy reduces mean step latency by \TODO{5.75\%} while moving \TODO{49\%} less expert weight than fixed-interval policy.
Figure~\ref{fig:figrequestdriftsteps}b plots mean latency reduction over the default placement against total weight moved. Compared with fixed-interval policies, our method reduces mean predicted latency and weight movement by \TODO{3.2\%} and \TODO{79.0\%} on average, respectively.

\begin{figure}
	\centering
	\includegraphics[width=1\linewidth]{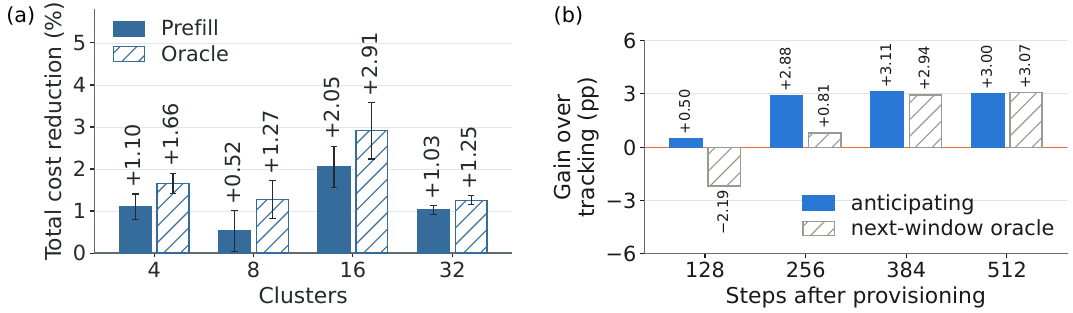}
	\caption{(a) Total cost reduction from placement-aware request scheduling. (b) Performance gains over tracking on semantic-level drift.}
	\label{fig:figsemanticruntime}
\end{figure}

We evaluate the scheduler of Section~\ref{s:request-level} on fleets of 4-32 clusters with different placements. Requests arrive in trace order and go to the cluster with the smallest predicted load increase. An oracle knowing each request's footprint in advance serves as a reference. Figure~\ref{fig:figsemanticruntime}(a) shows our method reduces total predicted step latency by \TODO{1.2\%} on average.

\textbf{Semantic Level.}
We evaluate our method at one selected workload-composition change. The tracking baseline searches the current workload without reweighting. Our method blends the current mix with that of the requests admitted in the preceding 400 steps and searches on the current requests reweighted to this target. The next-window oracle uses the same procedure with the actual composition 400 steps ahead. Each placement is searched once, kept fixed, and scored by its predicted latency reduction over the default placement at later steps. Figure~\ref{fig:figsemanticruntime}(b) shows additional gains of \TODO{2.88, 3.11, and 3.00} percentage points over tracking at 256, 384, and 512 steps after provisioning, respectively. The oracle is not a placement upper bound, since future composition alone does not specify future expert loads.

\textbf{End-to-End Performance.}
Finally, we replay one day of Qwen3-235B serving traces, 40{,}115 requests and 31.9M decode tokens, through an EP8 cluster with continuous batching at batch size 16384, with all mechanisms of Section~\ref{s:design} enabled. 
We then time \TODO{eight} segments of the replay, spread over the day, on each platform under the placements in service.
Relative to the token-balanced placement, our runtime reduces latency by \TODO{18.0\%} on 8$\times$A100, \TODO{43.4\%} on 8$\times$RTX 3090, and \TODO{22.2\%} on the waferscale chip.
The lead comes from refreshing the placement as the workload drifts and from pricing candidates with the evaluator rather than balancing tokens, and each drift-triggered install moves \TODO{83\%} less expert weight than rebuilding the token-balanced placement.

\section{CONCLUSION}
\label{s:conclusion}

We develop a platform-aware evaluator and runtime that select and maintain expert placements as MoE serving workloads evolve. By modeling computation, communication, and their interaction, the system
 adapts placement at token, request, and semantic timescales.

\bibliographystyle{ACM-Reference-Format}

\bibliography{refs}

\clearpage
\appendix
\makeatletter
\global\@ACM@balancefalse
\makeatother

\section{Fast Effective Bandwidth Estimation}
\label{app:fast-flow-completion}
\label{app:comm-solver}

\hspace*{\parindent}\textbf{Algorithm mechanism.} The algorithm uses a fixed
number of refinement
rounds to approximate bandwidth contention caused by overlapping flows. It
first constructs rank-pair flows from the nonzero entries of the communication
matrix $Q$. The release time of each flow is determined by the ready times of
its two endpoints and a fixed startup latency. During initialization,
contention among flows is ignored. The effective bandwidth of each flow is
estimated from the resources along its communication path under the
contention-free condition, and the initial completion time is computed
accordingly. The algorithm then performs $M$ synchronous refinement rounds. In
round $i$, the completion time $T_f^{(i-1)}$ predicted in the previous round
determines the active interval of each flow, which is further used to identify
the competing flows on each communication resource at any time. For each flow,
the algorithm uniformly selects $J$ midpoint samples over its predicted active
interval. At each sample time, it computes the bandwidth provided by each
resource according to the platform-specific sharing rule, and uses the minimum
bandwidth along the path as the flow rate at that time. The $J$ sampled rates
are averaged to obtain the effective bandwidth in the current round, which is
then used to update the predicted flow completion time. All flows in the same
round use only the state from the previous round, so their updates are
independent and can be performed in parallel. After $M$ refinement rounds, the
algorithm returns the final effective bandwidth estimate for each rank pair.

\textbf{Complexity analysis.} Let $F=|\mathcal{F}|$ denote the number of
nonzero flows, $I=\sum_{f\in\mathcal{F}}|\Pi_f|$ denote the total path length
of all flows, and $\bar{H}$ denote the average number of communication
resources traversed by a flow. The initialization stage visits all flows and
their paths, and therefore has a cost proportional to $I$. In each refinement
round, the algorithm first builds the flow-overlap information on each resource
according to the active intervals predicted in the previous round. It then
evaluates $J$ time samples for each flow. At each sample, the active flows on
the resources along the path are queried, and the corresponding resource
bandwidths are computed according to the platform-specific sharing rule. With
a resource interval index and logarithmic-time active-state queries, the
computational complexity of one refinement round is
$O(I\log I+FJ\bar{H}\log F)$. The total complexity is therefore
$O\!\left(M\left[I\log I+FJ\bar{H}\log F\right]\right)$.

Since $M$ and $J$ are fixed parameters, the algorithm has a bounded
computational budget and allows the bandwidth estimates of different flows to
be evaluated in parallel within each round.

\providecommand{\algorithmtextformat}{\normalsize}
\newcommand{\AlgComment}[1]{%
  \Statex \(\triangleright\)\ \parbox[t]{0.90\linewidth}{\raggedright #1}%
}

\begin{algorithm}[H]
\caption{Fast Effective Bandwidth Estimation}
\label{alg:fast-flow-completion}
\algorithmtextformat
\begin{algorithmic}[1]
\Statex \textbf{Input:} ready times $\mathbf{u}$, payload matrix $Q$; platform $\mathcal{P}$, rounds $M$, samples $J$
\Statex \textbf{Output:} effective bandwidth $\bar{B}$ for all flows
\Statex
\Statex \textbf{Step 1: Initialize flows without contention}
\State $\mathcal{F} \gets \{f_{s,r} \mid Q_{s,r} > 0\}$
\For{each flow $f=f_{s,r}\in\mathcal{F}$}
  \State $\operatorname{src}(f) \gets s;\quad \operatorname{dst}(f) \gets r$
  \State $q_f \gets Q_{s,r}$
  \State $\Pi_f \gets \operatorname{Route}_{\mathcal{P}}(s,r)$
  \State $\tau_f \gets \max\{u_s,u_r\}+\lambda_f$
  \State $\displaystyle
    \bar{B}_f^{(0)} \gets
    \min_{k\in\Pi_f}
    \left\{
      b_{\mathcal{P},k}(q_f)\cdot
      w_{\mathcal{P}}\bigl(k,f,\{f\}\bigr)
    \right\}$
  \AlgComment{Initialize without competing flows.}
  \State $\displaystyle T_f^{(0)} \gets \tau_f+q_f/\bar{B}_f^{(0)}$
\EndFor
\Statex
\Statex \textbf{Step 2: Refine flow completion times for $M$ rounds}
\For{$i\gets 1$ to $M$}
  \State $\displaystyle
    \mathcal{A}_k^{(i-1)}(t) \gets
    \{g\in\mathcal{F}\mid k\in\Pi_g,\;
      \tau_g\le t<T_g^{(i-1)}\}$
  \AlgComment{Flows predicted to share resource $k$ at time $t$.}
  \For{each flow $f\in\mathcal{F}$ \textbf{in parallel}}
    \AlgComment{All flows use the same previous-round state.}
    \State $\bar{B}_f^{(i)} \gets 0$
    \For{$j\gets 1$ to $J$}
      \State $\displaystyle
        t_{f,j} \gets
        \tau_f+
        \left(j-\frac{1}{2}\right)
        \frac{T_f^{(i-1)}-\tau_f}{J}$
      \AlgComment{Sample the midpoint of interval $j$.}
      \State $\displaystyle
        \rho_{f,j} \gets \min_{k\in\Pi_f}
          b_{\mathcal{P},k}(q_f)\cdot
          w_{\mathcal{P}}\bigl(k,f,\mathcal{A}_k^{(i-1)}(t_{f,j})\bigr)$
      \AlgComment{The path rate is limited by its bottleneck resource.}
      \State $\displaystyle
        \bar{B}_f^{(i)} \gets \bar{B}_f^{(i)}+\rho_{f,j}/J$
    \EndFor
    \State $\displaystyle
      T_f^{(i)} \gets \tau_f+q_f/\bar{B}_f^{(i)}$
  \EndFor
\EndFor
\Statex
\For{each flow $f=f_{s,r}\in\mathcal{F}$}
  \State $\bar{B}_{s,r} \gets \bar{B}_f^{(M)}$
\EndFor
\State \Return $\bar{B}$
\end{algorithmic}
\end{algorithm}

\end{document}